\documentclass[11pt,letterpaper]{article}

\usepackage[utf8]{inputenc}
\usepackage[T1]{fontenc}
\usepackage{lmodern}
\usepackage{microtype}
\usepackage{graphicx}
\usepackage{amsmath,amssymb,amsthm}
\usepackage{hyperref}
\usepackage[margin=1in]{geometry}
\usepackage{booktabs}
\usepackage{array}
\usepackage{longtable}
\usepackage{xcolor}
\usepackage{titlesec}
\usepackage{caption}
\usepackage{enumitem}
\setlist{nosep}
\usepackage{tikz}
\usetikzlibrary{arrows.meta,positioning,shapes.geometric,calc,fit,backgrounds}
\usepackage{pgfplots}
\pgfplotsset{compat=1.18}
\usepackage{url}
\hypersetup{
    colorlinks=true,
    linkcolor=blue,
    citecolor=blue,
    urlcolor=blue,
    bookmarksnumbered=true,
    pdfborder={0 0 0}
}

\titleformat{\section}{\normalfont\Large\bfseries}{\thesection}{1em}{}
\titleformat{\subsection}{\normalfont\large\bfseries}{\thesubsection}{1em}{}
\titleformat{\subsubsection}{\normalfont\normalsize\bfseries}{\thesubsubsection}{1em}{}

\newtheorem{theorem}{Theorem}[section]
\newtheorem{proposition}[theorem]{Proposition}
\theoremstyle{definition}

\newtheorem{example}[theorem]{Example}
\theoremstyle{remark}

\begin{document}

\title{\Large\bfseries Anomalous API Request Detection using\\
LLM-Assisted Factorized Naive Bayes}

\author{%
\begin{tabular}{cc}
Amir Mukeri & Ramesh Dhanalakota \\
{\small\texttt{amirmukeri@microsoft.com}} &
{\small\texttt{radhanal@microsoft.com}} \\[0.75em]
Himanshu Gupta & Rakesh Mishra \\
{\small\texttt{higupta@microsoft.com}} &
{\small\texttt{mishrarakesh@microsoft.com}} \\[0.75em]
\multicolumn{2}{c}{Microsoft India R\&D Pvt.\ Ltd.}
\end{tabular}}
\date{}

\maketitle

\begin{abstract}
Detecting malicious API requests is difficult because legitimate changes, such
as newly deployed endpoints, can be as rare as previously unseen attacks. A
detector based on rarity alone therefore produces excessive false positives or
misses novel threats. We present an unsupervised detection framework for general
API request logs that combines Factorized Naive Bayes with lexical $n$-gram
analysis and LLM-assisted triage. The framework normalizes each URI into a stable
pattern signature and represents each request with more than 60 behavioral,
structural, and contextual features. It converts the resulting joint probability
into a surprise score, applies power-law damping, and weights the score by the
amount of historical support for the pattern. This reliability weighting acts as
Bayesian shrinkage: estimates from sparse patterns are treated cautiously, while
well-supported patterns retain their full statistical strength. Reliability-
tiered thresholds and a gated OR rule combine the probabilistic score with an
independent lexical rarity signal. A multi-stage pipeline then removes scanner
and benign noise, deduplicates related anomalies, and uses an LLM to perform
automated L1 SOC triage. We evaluated the framework on billions of HTTP requests
collected over 10 days. The statistical stage flagged $0.00003\%$ of requests,
and the complete pipeline reduced the output to 2--5 prioritized threats per
day. On a held-out set of 71 novel suspicious patterns, tiered thresholding
achieved $100\%$ recall with a $0.006\%$ absolute increase in the false-positive
rate. Live validation shows that the stages serve complementary roles: the
statistical model provides broad recall, while LLM-assisted triage assesses
impact and prioritizes analyst response.
\end{abstract}


\section{Introduction}

\subsection{Operational Context}
The method analyzes API request logs collected at a gateway, proxy, application,
or similar observation point. Such logs provide a broad view of how clients
interact with API endpoints and may contain traces of SQL injection, cross-site
scripting, path traversal, command execution, and other forms of API abuse.
Because the method models request behavior rather than a particular logging
source, it can operate on successful, failed, allowed, or blocked requests when
the relevant fields are available.

Our goal is to identify suspicious API requests early enough to support
investigation and response. The model combines the target URI with source
context, authentication metadata, protocol features, response status, and
user-agent characteristics to separate malicious activity from legitimate
traffic. The input is a stream of API request events; specific stores, schemas,
and deployment identifiers are outside the scope of this paper.

\subsection{Problem Statement}
A modern API platform may process billions of requests per day and produce
hundreds of gigabytes of logs. This traffic includes a mixture of:
\begin{itemize}
  \item \textbf{Normal traffic}: legitimate user and service-to-service requests;
  \item \textbf{Internet scan and bot traffic}: vulnerability scanners, crawlers,
  and automated probes arriving from external sources;
  \item \textbf{Novel legitimate patterns}: continuously deployed features and endpoints;
  \item \textbf{Malicious attacks}: injection, traversal, command execution, and API abuse.
\end{itemize}
The main challenge is that \emph{statistical rarity does not imply maliciousness}:
a new feature and a new exploit can both have low prior probability. Flagging
every rare event creates too many false positives, while broadly suppressing rare
events can hide novel attacks. The system must therefore consider behavior across
several dimensions instead of relying on a single rarity signal.

\subsection{Platform}
The pipeline runs on a distributed data-processing cluster (Apache Spark),
which can process hundreds of gigabytes of API logs each day with sub-hour
detection latency.

\subsection{Contributions}
\begin{enumerate}
  \item \textbf{URI stemming and pattern normalization} that collapses volatile
  URIs (GUIDs, numeric IDs, timestamps) into stable \emph{pattern signatures}
  that can anchor the statistical model.
  \item \textbf{Reliability-weighted surprise scoring} that discounts estimates
  from patterns with little historical support, which we show is a form of
  Bayesian shrinkage.
  \item \textbf{Tiered adaptive thresholds} that adjust sensitivity according to
  pattern reliability while remaining strict for well-supported patterns.
  \item \textbf{Gated OR fusion} that combines an independent lexical $n$-gram
  signal with the probabilistic signal, followed by a \textbf{six-stage filtering
  pipeline} that ends with LLM severity assessment.
  \item \textbf{Operational validation} showing how the statistical stage
  provides recall while the LLM assessment helps analysts prioritize threats.
\end{enumerate}

\section{Related Work}
We study unsupervised anomaly detection for \emph{API requests and URI patterns}
at production scale. We first review work on malicious URLs, HTTP requests, and
web-application attacks, then cover the statistical methods used in our model.
Table~\ref{tab:related} compares our approach with the closest systems.

\subsection{Malicious-URL and lexical URI detection}
Many systems classify URLs using lexical and host-based features. ``Beyond
Blacklists'' uses lexical and registration signals~\cite{ma2009}, while Sahoo et
al.\ survey machine-learning methods for malicious-URL detection~\cite{sahoo2017}.
The \textsc{eXpose} model applies a character-level CNN to URLs, file paths, and
registry keys~\cite{saxe2017}. These systems are usually supervised and focus on
external phishing or malware pages. In contrast, we analyze API requests without
a labeled malicious dataset, anchor the model on a stemmed URI pattern, and
target server-side attacks such as RCE, SSRF, and path traversal.

\subsection{HTTP-request and web-application attack detection}
The closest work models the structure of HTTP requests sent to server-side
applications. Kruegel and Vigna model parameter length, character distribution,
and token structure~\cite{kruegel2003}, and later extend the approach to a
multi-model system~\cite{kruegel2005}. Robertson et al.\ add generalization and
attack-type characterization~\cite{robertson2006}. PAYL~\cite{wang2004} and
Anagram~\cite{wang2006} model byte $n$-gram distributions, while Ingham and Inoue
compare several HTTP anomaly-detection methods~\cite{ingham2007}. Spectrogram
uses a mixture of Markov chains to model request strings~\cite{song2009}.

Later work often uses the CSIC 2010 HTTP dataset~\cite{csic2010}. Examples
include self-learning web application firewalls~\cite{torrano2009},
$n$-gram/PCA-SVM request analysis~\cite{zolotukhin2014}, and surveys of
server-side attack detection~\cite{corona2010}. These systems often inspect
request parameters or payload bytes on small benchmarks. Our model instead uses
the \emph{URI pattern} as its anchor and combines lexical $n$-grams with
conditional behavior such as method, status, user agent, source, and IP class.
It also weights evidence by sample size, which helps separate new benign
endpoints from rare malicious traffic at production scale.

\subsection{Deep learning for HTTP/web anomaly}
Representation-learning methods include RNN-based web-attack
detection~\cite{liang2017}, stacked autoencoders on CSIC~\cite{vartouni2018},
HTTP2vec request embeddings~\cite{gniewkowski2021}, and character-level
models~\cite{saxe2017}. These methods can learn strong features. However, they
can be expensive to run and difficult to explain for each alert. Our
probabilistic core is lightweight and interpretable because each alert can be
decomposed into per-feature log-probability contributions. The language model
runs only during final triage, not in the main detection path.

\subsection{API security context and rule-based defenses}
The OWASP Top 10~\cite{owasp2021} and OWASP API Security Top
10~\cite{owaspapi2023} describe much of the attack surface, while API fuzzers such
as RESTler~\cite{atlidakis2019} can test it. Production defenses also rely on
signature rules, including web application firewall rules, but these controls can
miss new attack patterns. We therefore use statistical detection and LLM triage
to complement, rather than replace, rule-based controls.

\subsection{Statistical foundations}
Our model builds on established methods, including Naive Bayes and its robustness
when independence assumptions do not hold exactly
~\cite{rish2001,domingos1997,zhang2004}. Other foundations include additive and
language-model smoothing~\cite{manning1999,chen1999}; confidence intervals and
Bayesian shrinkage~\cite{wilson1927,james1961,efron1977,gelman2013}; and conformal
prediction~\cite{vovk2005}. We also draw on profile-based intrusion
detection~\cite{denning1987}, anomaly-detection surveys
~\cite{chandola2009,garcia2009,ahmed2016,buczak2016}, and work on the gap between
research and operational use~\cite{sommer2010,gates2006}. Classic outlier methods
provide further context~\cite{breunig2000,scholkopf2001,liu2008}, and the triage
stage draws on large language models~\cite{brown2020,openai2023}. Our contribution
is to combine these methods with URI stemming and reliability-tiered thresholds
for API and URI anomaly detection.

\subsection{Positioning}
Table~\ref{tab:related} compares our approach with related web-attack detectors.
Our contribution lies in combining URI-pattern anchoring, reliability-weighted
surprise, tiered thresholds, and gated OR fusion of probabilistic and lexical
signals. An LLM-based final stage reduces the output to a volume that analysts
can review.

\begin{table}[ht]
\centering\small
\caption{Positioning against representative web-attack / URI anomaly detectors.}
\label{tab:related}
\begin{tabular}{@{}>{\raggedright\arraybackslash}p{2.4cm} >{\raggedright\arraybackslash}p{2.5cm} >{\raggedright\arraybackslash}p{2.1cm} >{\raggedright\arraybackslash}p{2.0cm} >{\raggedright\arraybackslash}p{2.6cm}@{}}
\toprule
Approach & Target surface & Learning & Explainable & Novel-threat handling \\
\midrule
Kruegel \& Vigna~\cite{kruegel2003,kruegel2005} & Web-app parameters & Unsupervised profiles & Moderate & Weak on benign novelty \\
PAYL / Anagram~\cite{wang2004,wang2006} & Payload bytes & Unsupervised $n$-gram & Low & Mimicry-focused \\
Malicious-URL ML~\cite{ma2009,saxe2017} & External URLs (phishing) & Supervised & Low & Requires labels \\
Deep learning~\cite{zolotukhin2014,vartouni2018,liang2017} & HTTP requests (CSIC) & Supervised DL & Low & Benchmark-bound \\
\textbf{Ours} & API requests / URI patterns & Unsupervised $+$ LLM triage & High (per-feature surprise) & Explicit benign vs.\ malicious \\
\bottomrule
\end{tabular}
\end{table}

\section{System Architecture}
The pipeline has three logical layers.

\paragraph{Ingestion and normalization.} API request events are read from a log
source into the processing cluster. URI stemming replaces dynamic values with
typed placeholders to produce the pattern signature, after which the pipeline
extracts more than 60 features across five dimensions: pattern, HTTP semantics,
source context, $n$-grams, and scanner flags.

\paragraph{Detection engine.} A Factorized Naive Bayes model computes a
damped, reliability-weighted surprise score for each request, while a separate
lexical $n$-gram stage computes rarity metrics. Gated OR logic combines the two
signals (Section~\ref{sec:gated}).

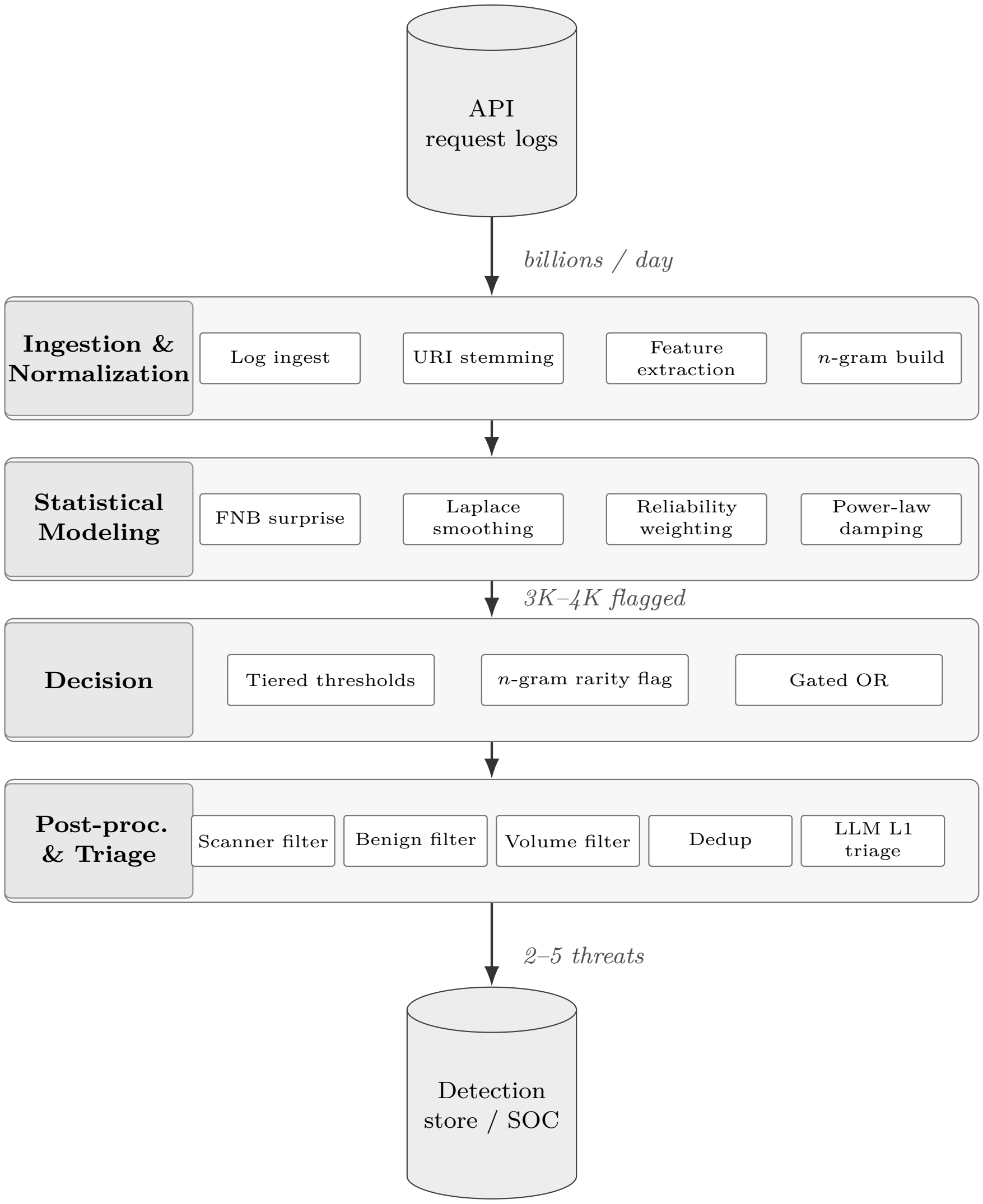
\begin{figure}[tp]
\centering
\begin{tikzpicture}[
  font=\footnotesize,
  band/.style={draw=black!55, rounded corners=3pt, fill=gray!6,
               minimum width=11.5cm, minimum height=1.45cm},
  header/.style={draw=black!45, fill=gray!18, rounded corners=2pt, anchor=west,
                 align=center, text width=2.15cm, minimum height=1.35cm,
                 font=\scriptsize\bfseries, inner sep=1pt},
  chip/.style={draw=black!55, fill=white, rounded corners=1pt, align=center,
               font=\tiny, inner sep=2pt, minimum height=6mm, text width=1.75cm},
  store/.style={draw=black!75, cylinder, shape border rotate=90, aspect=0.32,
                fill=gray!14, align=center, minimum width=2.0cm, minimum height=2.5cm,
                text width=1.6cm, inner sep=1pt, font=\scriptsize},
  arr/.style={-{Latex[length=2.4mm]}, black!80, thick},
  vol/.style={font=\scriptsize\itshape, text=black!70, fill=white, inner sep=1.5pt}
]
\node[band] (b1) at (0, 0)    {};
\node[band] (b2) at (0,-1.9)  {};
\node[band] (b3) at (0,-3.8)  {};
\node[band] (b4) at (0,-5.7)  {};
\node[header] at (b1.west) {Ingestion \&\\ Normalization};
\node[header] at (b2.west) {Statistical\\ Modeling};
\node[header] at (b3.west) {Decision};
\node[header] at (b4.west) {Post-proc.\\ \& Triage};
\node[chip] at (-2.5, 0) {Log ingest};
\node[chip] at (-0.1, 0) {URI stemming};
\node[chip] at ( 2.3, 0) {Feature extraction};
\node[chip] at ( 4.6, 0) {$n$-gram build};
\node[chip] at (-2.5,-1.9) {FNB surprise};
\node[chip] at (-0.1,-1.9) {Laplace smoothing};
\node[chip] at ( 2.3,-1.9) {Reliability weighting};
\node[chip] at ( 4.6,-1.9) {Power-law damping};
\node[chip, text width=2.3cm] at (-1.9,-3.8) {Tiered thresholds};
\node[chip, text width=2.3cm] at ( 1.1,-3.8) {$n$-gram rarity flag};
\node[chip, text width=2.3cm] at ( 4.1,-3.8) {Gated OR};
\node[chip, text width=1.55cm] at (-2.7,-5.7) {Scanner filter};
\node[chip, text width=1.55cm] at (-0.9,-5.7) {Benign filter};
\node[chip, text width=1.55cm] at ( 0.9,-5.7) {Volume filter};
\node[chip, text width=1.55cm] at ( 2.7,-5.7) {Dedup};
\node[chip, text width=1.55cm] at ( 4.5,-5.7) {LLM L1 triage};
\node[store] (src) at (0, 2.75) {API request logs};
\node[store] (dst) at (0,-8.85) {Detection store / SOC};
\draw[arr] (src.south) -- (b1.north);
\draw[arr] (b1.south) -- (b2.north);
\draw[arr] (b2.south) -- (b3.north);
\draw[arr] (b3.south) -- (b4.north);
\draw[arr] (b4.south) -- (dst.north);
\node[vol, anchor=west] at (0.3, 1.15)  {billions / day};
\node[vol, anchor=west] at (0.3,-2.85)  {3K--4K flagged};
\node[vol, anchor=west] at (0.3,-7.05)  {2--5 threats};
\end{tikzpicture}
\caption{Layered system architecture. Data flows from API request logs through
ingestion, statistical modeling, decision, and triage, with representative
volumes shown at key stages.}
\label{fig:pipeline}
\end{figure}

\paragraph{Filtering and triage.} Flagged anomalies pass through scanner and
benign-noise filters, with an optional stage that detects scanners by request
volume. The pipeline then deduplicates the results, applies LLM severity
assessment, and writes structured records to a detection store for Security
Operations Center (SOC) review. Figure~\ref{fig:pipeline} shows the full flow and
representative data volumes.

\section{Mathematical Framework}

\subsection{URI Stemming and Pattern Normalization}
Raw URIs often contain GUIDs, session tokens, IDs, and timestamps, causing the
same logical endpoint to appear in many forms. We reduce each URI to a canonical
\emph{pattern signature} by replacing dynamic values with typed placeholders in
a fixed order:
UUID $\to$ \texttt{\{dynamic\}}, semantic version $\to$ \texttt{\{ver\}},
date/timestamp $\to$ \texttt{\{date\}}, long numeric $\to$ \texttt{\{num\}},
long hex $\to$ \texttt{\{hex\}}, base64 $\to$ \texttt{\{b64\}}, high-entropy or
long slug $\to$ \texttt{\{id\}}, and email $\to$ \texttt{\{email\}}. For example,
\[
\texttt{/api/users/a7f3\ldots/profile}
\;\longrightarrow\;
\texttt{/api/users/\{dynamic\}/profile}.
\]
The stemmed pattern becomes the conditioning variable for later probability
estimates. By grouping training data across dynamic URI instances, it increases
statistical support while preserving endpoint structure for $n$-gram analysis.

\subsection{Factorized Naive Bayes Model}
For a request with feature vector $\mathbf{x}$ and stemmed pattern $p$, we model
\begin{equation}
P(\mathbf{x}) = P(p) \prod_{i=1}^{n} P(\text{feature}_i \mid p),
\end{equation}
assuming features are conditionally independent given $p$. Working in log space to
avoid numerical underflow, we define the \emph{raw surprise score} as the negative
log-probability:
\begin{equation}
S_{\text{raw}}(\mathbf{x}) = -\log P(\mathbf{x})
= -\log P(p) - \sum_{i=1}^{n}\log P(\text{feature}_i \mid p).
\end{equation}
A higher $S_{\text{raw}}$ means that an event is less probable and therefore more
anomalous. The model uses five feature dimensions covering pattern probability
($d{=}1$), HTTP semantics ($d{=}2$), source context ($d{=}5$), lexical $n$-grams
($d{=}50{+}$), and a scanner flag ($d{=}1$). HTTP features include method and
status conditionals, while source features include user-agent family, host
environment, TLD, IP-reputation class, and client-service tag. Lexical features
include three-token path frequencies, the rare-$n$-gram ratio, and URI entropy.
Table~\ref{tab:features} gives representative examples.

\subsection{Feature Set}
The model divides each request into five feature families
(Table~\ref{tab:features}) that capture useful behavior while remaining
inexpensive to compute at scale. Conditional features are estimated for each
stemmed pattern, whereas structural and lexical features come directly from the
URI. We describe these signals but omit deployment-specific columns and source
identifiers.

\textbf{Pattern and structure.} The base pattern probability $P(p)$ captures how
common an endpoint template is, while structural features describe its lexical
shape. These include path depth, segment and placeholder counts, token-type
counts, file extensions, high-entropy tokens, URI length, and Shannon entropy.

\textbf{HTTP semantics.} Conditional distributions of the request method and
status class reveal unusual request and outcome combinations; for example, a
successful response may be unusual for a pattern that normally returns an error.

\textbf{Source and actor context.} Conditionals over user-agent family, host
environment, and TLD describe the source of a request. The model also uses an IP
reputation class, an internal-or-external client tag, and user-agent properties
such as length, entropy, and library, headless, or suspicious flags.

\textbf{Lexical $n$-grams.} Token 3-grams over the path yield per-gram
frequencies, from which we compute the average frequency, minimum frequency, and
rare-$n$-gram ratio. Together, these values form the structural signal used by
the gated OR decision.

\textbf{Scanner flag.} A single binary indicator marks requests matching known
scanner signatures.

\begin{table}[t]
\centering\small
\caption{Feature families across the five modelling dimensions (representative,
not exhaustive; stated at the signal level, without deployment-specific fields).}
\label{tab:features}
\begin{tabular}{@{}>{\raggedright\arraybackslash}p{2.6cm}>{\raggedright\arraybackslash}p{1.5cm}>{\raggedright\arraybackslash}p{8.3cm}@{}}
\toprule
Dimension & Approx.\ size & Representative features \\
\midrule
Pattern \& structure & 1 $+\sim$15 & base pattern probability $P(p)$; path depth; placeholder \& segment counts; per-type token counts (numeric, hex, base64, GUID, version); has-extension; high-entropy-token flag; URI length; URI Shannon entropy \\
HTTP semantics & 2 & $P(\text{method}\mid p)$; $P(\text{status class}\mid p)$ \\
Source \& actor context & $\sim$9 & $P(\text{UA family}\mid p)$; $P(\text{host env}\mid p)$; $P(\text{TLD}\mid\text{env})$; provider IP-reputation class; client service tag (internal/external); UA length, entropy, and library/headless/suspicious flags \\
Lexical $n$-gram & 50+ & token 3-gram path frequencies; average \& minimum $n$-gram frequency; rare-$n$-gram ratio \\
Scanner & 1 & known-scanner signature flag \\
\bottomrule
\end{tabular}
\end{table}

\subsection{Laplace Smoothing}
We use additive smoothing for feature and pattern combinations that were not seen
during training~\cite{manning1999}:
\begin{equation}
P(\text{feature}_i = v \mid p) = \frac{\text{count}(p,v) + \alpha}{\text{count}(p) + \alpha\,|V_i|},
\end{equation}
Here, $\alpha = 1.0$ and $|V_i|$ is the number of possible values for feature
$i$. Smoothing keeps every probability above zero while still assigning little
mass to rare combinations.

\subsection{Reliability-Weighted Scoring}
\begin{figure}[t]
\centering
\begin{tikzpicture}
\begin{axis}[
  width=0.82\linewidth, height=5cm,
  xmode=log, domain=1:10000, samples=200,
  xlabel={pattern support $s$ (log scale)}, ylabel={reliability $r(s)$},
  ymin=0, ymax=1.02, grid=both, font=\small
]
\addplot[very thick, blue] {1/(1+500/x)};
\draw[dashed] (axis cs:500,0) -- (axis cs:500,0.5) -- (axis cs:1,0.5);
\node[anchor=south west, font=\footnotesize] at (axis cs:560,0.5) {$r=0.5$ at $s=K=500$};
\end{axis}
\end{tikzpicture}
\caption{Reliability weight $r(s)=1/(1+K/s)$ versus pattern support ($K=500$):
half-confidence at $s=K$, approaching $1$ for well-supported patterns.}
\label{fig:reliability}
\end{figure}
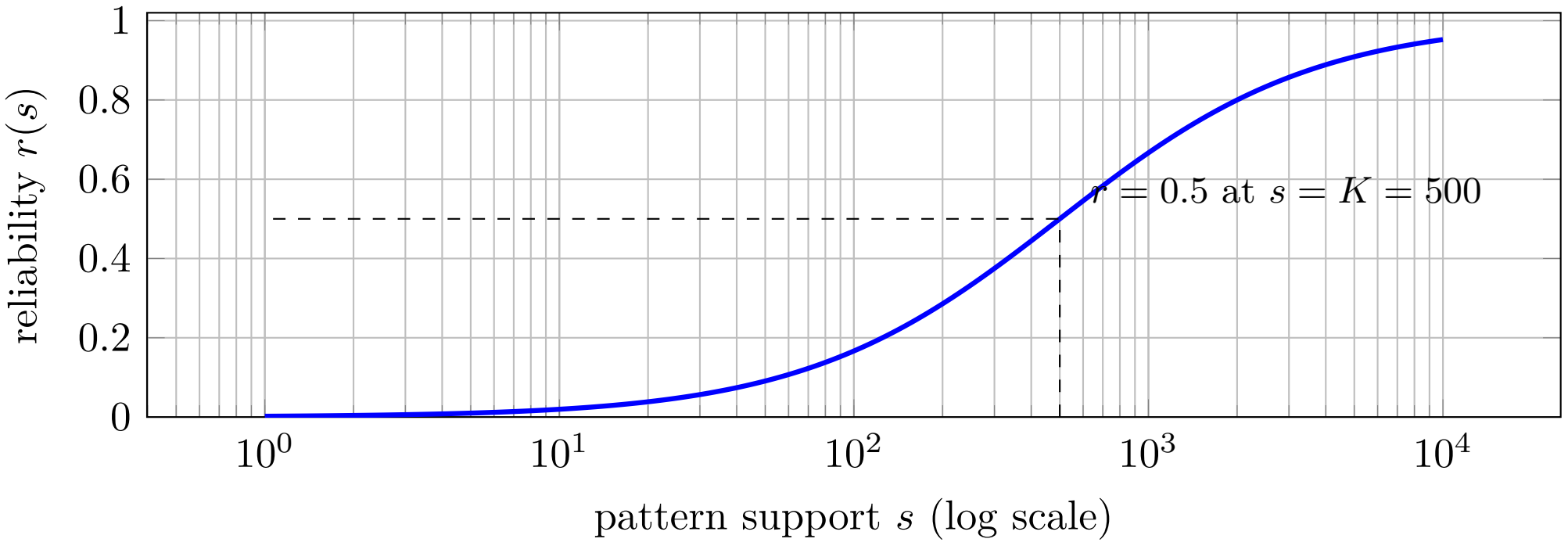

Estimates based on a few observations are unreliable. For example, a pattern seen
10 times may return status 200 every time, giving $\hat P(200)=1.0$ despite a
sample too small for high confidence. We therefore define reliability as a
function of pattern support:
\begin{equation}
r(\text{support}) = \frac{1}{1 + K/\text{support}},
\end{equation}
where $K$ sets the sample size needed for confidence; in our deployment,
$K\approx500$. Reliability approaches 1 as support grows, equals 0.5 when support
equals $K$, and approaches 0 as support falls. A pattern absent from training
receives a default reliability of 0.25. Table~\ref{tab:reliability} lists example
values, and Figure~\ref{fig:reliability} shows the full curve. Patterns need
roughly $K$ observations before the model uses their estimates at full strength;
with less data, their surprise scores are discounted so that a new endpoint
cannot trigger an alert through rarity alone.

\begin{table}[h]
\centering
\caption{Reliability values for $K=500$.}
\label{tab:reliability}
\begin{tabular}{rll}
\toprule
Support & $r$ & Interpretation \\
\midrule
10{,}000 & 0.95 & very high confidence \\
5{,}000  & 0.91 & high confidence \\
1{,}000  & 0.67 & medium confidence \\
500      & 0.50 & half confidence ($K$) \\
100      & 0.17 & low confidence \\
10       & 0.02 & very low confidence \\
0        & 0.25 & default (unseen pattern) \\
\bottomrule
\end{tabular}
\end{table}

\subsection{Damping and Final Score}
We use power-law damping to stop extremely rare patterns from dominating, then
apply the reliability weight:
\begin{equation}
S_{\text{damped}}(\mathbf{x}) = |S_{\text{raw}}(\mathbf{x})|^{\gamma}, \qquad
S_{\text{final}}(\mathbf{x}) = S_{\text{damped}}(\mathbf{x}) \cdot r(\text{support}),
\end{equation}
where $\gamma = 0.85$. When missing conditional combinations require fallback
values, an additional penalty reduces reliability to
$r_{\text{adj}} = r\,\beta^{m}$, where $m$ is the number of fallback components
and $\beta = 0.7$.

\subsection{Lexical \texorpdfstring{$n$}{n}-gram Stage}
\label{sec:ngram}
An independent Stage-1 signal provides a deterministic, fast, and explainable
measure of lexical rarity. It tokenizes the pattern signature, extracts token
$n$-grams ($k=2\ldots4$), and builds a frequency table over a rolling training
window. Its outputs include the mean $n$-gram frequency, the minimum frequency,
and a percentile-based rarity flag. Because the stage uses frequencies rather
than attack rules, it gives analysts a direct reason, such as ``rare bigram,''
while also supplying continuous features to the probabilistic model.

\section{Distinguishing Rare-Legitimate from Rare-Suspicious}
The model looks for unusual behavior across several dimensions. Rare but
legitimate traffic is often unusual in only one or two dimensions, whereas
suspicious traffic may be unusual in five or more.

\begin{example}[Rare-but-legitimate: new feature]
A dashboard endpoint \texttt{/api/new-dashboard} was deployed yesterday. Its
pattern is rare, but its status ($200$), user agent (Chrome), source (internal),
and $n$-grams (``api'', ``dashboard'') are normal. The score is computed as
follows:
\begin{enumerate}[label=\arabic*.]
  \item The negative log-probabilities of the pattern and conditional features
  sum to $S_{\text{raw}}\approx9.15$. Most of this surprise comes from the new
  pattern rather than from inconsistent behavior.
  \item The pattern has support 50, so its reliability is
  $r(50)=1/(1+500/50)=1/11\approx0.091$.
  \item Power-law damping gives
  $S_{\text{damped}}=9.15^{0.85}\approx6.56$.
  \item Reliability weighting gives
  $S_{\text{final}}=6.56\times0.091\approx0.60$.
  \item At this reliability, the tiered threshold is approximately $3.45$.
  Because $0.60<3.45$, the request is \emph{not} flagged. The lexical detector
  also remains quiet because the URI tokens are familiar.
\end{enumerate}
The intuition is that rarity alone is not enough: limited history reduces the
confidence placed in the endpoint-specific probability estimate, while the other
features provide no evidence of malicious behavior.
\end{example}

\begin{example}[Rare-and-suspicious: XSS]
A first XSS attempt \texttt{/api/users?id=<script>\ldots</script>} is anomalous
across several dimensions: it returns status 200, comes from an unknown external
source, contains many rare tokens, and has high URI entropy. Its computation is:
\begin{enumerate}[label=\arabic*.]
  \item The lexical $n$-gram contribution to negative log-probability is about
  $42.5$. Pattern, status, source, and other conditionals contribute another
  $10.8$, giving $S_{\text{raw}}\approx42.5+10.8=53.3$.
  \item As an unseen pattern, it receives the default reliability $r=0.25$.
  This prevents a new URI from receiving full statistical confidence.
  \item Damping gives
  $S_{\text{damped}}=53.3^{0.85}\approx29.36$.
  Reliability weighting then gives
  $S_{\text{final}}=29.36\times0.25\approx7.34$.
  \item At $r=0.25$, the threshold factor is $0.40$. With the calibrated base
  threshold used in this example, $\theta(0.25)\approx6.90$. The statistical
  score therefore crosses the threshold because $7.34>6.90$.
  \item Independently, the rare-token ratio is $78\%$ and URI entropy is $5.8$,
  so the lexical $n$-gram detector also fires.
  \item The gated OR rule flags the request because both independent signals are
  positive; either one would be sufficient after its support gate.
\end{enumerate}
Unlike the new dashboard, this request is unusual in several mutually reinforcing
ways. Reliability weighting reduces uncertainty from the unseen pattern, but the
combined behavioral and lexical evidence remains strong enough to trigger.
\end{example}

\section{Tiered Adaptive Thresholding}
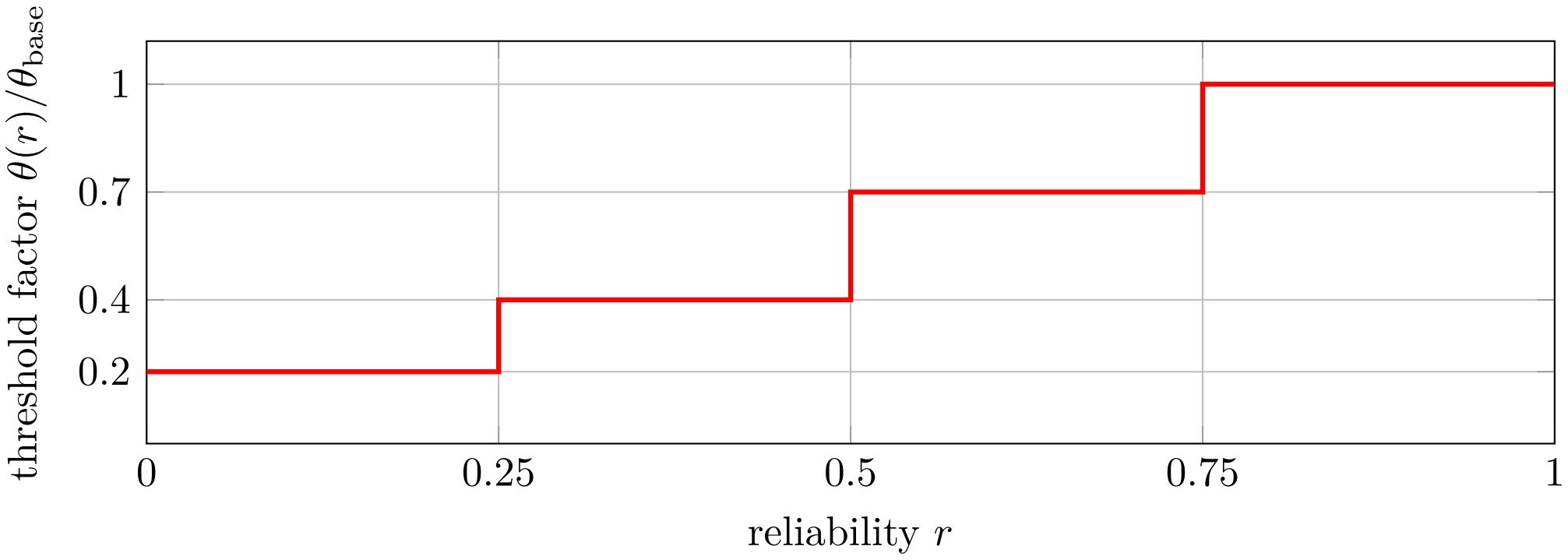
\begin{figure}[t]
\centering
\begin{tikzpicture}
\begin{axis}[
  width=0.82\linewidth, height=5cm,
  xlabel={reliability $r$}, ylabel={threshold factor $\theta(r)/\theta_{\mathrm{base}}$},
  xmin=0, xmax=1, ymin=0, ymax=1.12,
  ytick={0.2,0.4,0.7,1.0}, xtick={0,0.25,0.5,0.75,1.0},
  grid=both, font=\small
]
\addplot[very thick, red, const plot] coordinates {
  (0,0.2) (0.25,0.4) (0.5,0.7) (0.75,1.0) (1.0,1.0)
};
\end{axis}
\end{tikzpicture}
\caption{Reliability-tiered threshold factor. Lower-confidence patterns receive
lower cutoffs, raising sensitivity to novel-but-rare traffic.}
\label{fig:tiered}
\end{figure}

A fixed threshold treats every pattern in the same way, making it potentially too
strict for rare patterns or too lenient for common ones. We instead adjust the
threshold using reliability:
\begin{equation}
\theta(r) = \theta_{\text{base}} \cdot
\begin{cases}
1.00 & r \ge 0.75 \\
0.70 & 0.50 \le r < 0.75 \\
0.40 & 0.25 \le r < 0.50 \\
0.20 & r < 0.25
\end{cases}
\qquad
\text{Anomaly} = \mathbf{1}[\,S_{\text{final}} \ge \theta(r)\,].
\end{equation}
The base threshold is percentile-calibrated,
$\theta_{\text{base}} = \max\{\text{quantile}(S_{\text{final}}, p), \theta_{\text{floor}}\}$,
so it follows the score distribution. The floor prevents an overly lenient
cutoff. Reliability affects both the score and the threshold: low support reduces
the score, while a lower threshold preserves sensitivity. Figure~\ref{fig:tiered}
shows the four tiers.

\section{Gated OR Detection Logic}
\label{sec:gated}
The system combines two independent detectors:
\begin{enumerate}
  \item \textbf{Probability flag}: $S_{\text{final}} \ge \theta(r)$ (behavioral
  deviations in method/status/source);
  \item \textbf{$n$-gram flag}: rare-$n$-gram ratio $> 60\%$, or URI entropy
  $> 4.5$ bits, or average $n$-gram frequency in the bottom decile (structural
  attack signatures);
  \item \textbf{Support gate}: $n$-gram flags require a minimum pattern support to
  suppress noise;
  \item \textbf{Decision}: flag if \emph{either} the probability flag \emph{or}
  the $n$-gram flag fires.
\end{enumerate}
This OR rule captures both behavioral anomalies and structural URI anomalies,
including patterns that may not be visible to the probabilistic detector alone.

\section{Multi-Stage Filtering Pipeline}
Flagged anomalies pass through six stages, with Table~\ref{tab:pipeline}
summarizing the reduction at each stage.

\paragraph{Stage 1 -- Statistical detection.} The detector processes billions of
API requests and, after static-file removal and URI deduplication, returns 3{,}199
anomalies ($0.00003\%$).

\paragraph{Stage 2 -- Pattern filtering.} Tier 2A removes 200+ known scanner
signatures, including traversal, XSS, SQL injection, and command injection. It
keeps successful responses ($200$) but removes blocked probes ($403/404$), leaving
about 1{,}700 anomalies. Tier 2B then removes more than 100 known benign patterns,
such as health checks, telemetry, and file downloads, leaving about 1{,}500.

\paragraph{Stage 3 -- Volume-based scanner detection (optional).} Per-source-IP
analysis flags hosts with high volume ($\ge$90th percentile), high pattern
diversity ($>80\%$ unique), and a high block rate ($>70\%$). This catches
scanners that vary their signatures.

\paragraph{Stage 4 -- Deduplication.} Anomalies are grouped by pattern signature
in normal mode or by the first path segment in aggressive mode. The pipeline
keeps one representative from each group and ranks candidates by surprise,
persistence, scanner status, and source, leaving 5--15 candidates.

\paragraph{Stage 5 -- LLM-assisted L1 SOC triage.} A batch prompt provides context
for each anomaly, including the URI, pattern, method, status, source class, user
agent, probability features, and time metadata. The LLM returns severity, threat
category, a malicious flag, confidence, reasoning, and a recommended action,
leaving 2--5 high-confidence threats.

\paragraph{Stage 6 -- Detection-store export.} Confirmed threats are written to
the detection store with detection metadata, the LLM assessment, statistical
evidence, time context, and investigation fields for SOC triage.

\begin{table}[h]
\centering
\caption{Pipeline stages and reduction.}
\label{tab:pipeline}
\begin{tabular}{llll}
\toprule
Stage & Input & Output & Method \\
\midrule
1. Statistical detection & billions & 3{,}199 & Factorized NB + tiered thresholds \\
2A. Scanner filter & 3{,}199 & $\sim$1{,}700 & 200+ scanner signatures \\
2B. Benign-noise filter & $\sim$1{,}700 & $\sim$1{,}500 & 100+ benign patterns \\
3. Volume scanner (opt.) & $\sim$1{,}500 & $\sim$1{,}500 & per-IP behavioral stats \\
4. Deduplication & $\sim$1{,}500 & 5--15 & pattern grouping \\
5. LLM L1 triage & 5--15 & 2--5 & structured assessment \\
6. Detection export & 2--5 & 2--5 & structured export \\
\midrule
\textbf{Total} & \textbf{billions} & \textbf{2--5} & $99.99999995\%$ reduction \\
\bottomrule
\end{tabular}
\end{table}

\section{Theoretical Analysis}

\subsection{Why Factorization Separates the Two Regimes}
\begin{proposition}
Under conditional independence, if $k$ features each deviate to probability
$\epsilon \ll 1$, the joint probability decays as
$P(\mathbf{x}) \approx \prod_{i\in\text{anomalous}}\epsilon_i$.
\end{proposition}
Hence rare-but-legitimate traffic (1--2 anomalous features) gives
$P(\mathbf{x})\approx 10^{-2}$--$10^{-3}$, while rare-and-suspicious traffic
(5--10+ anomalous features) gives $P(\mathbf{x})\approx 10^{-10}$--$10^{-15}$.
The product creates an exponential gap between the two cases. The surprise score
captures this gap and makes the two regimes easier to separate.

\subsection{Reliability Weighting as Bayesian Shrinkage}
Our reliability weight implements the shrinkage estimator
\begin{equation}
\hat{P}_{\text{shrunk}}(x_i\mid p)
= r(\text{support})\,\hat{P}_{\text{MLE}}(x_i\mid p)
+ \big(1 - r(\text{support})\big)\,P_{\text{prior}}(x_i),
\end{equation}
This is the posterior mean of a hierarchical Bayesian model, where the weight
$w_i = n_i\sigma^2/(n_i\sigma^2 + \tau^2)$ plays the role of $r$ and $K$ acts as
the prior strength $\tau^2/\sigma^2$~\cite{gelman2013,efron1977}.
When $\text{support}\ll K$, the prior dominates and pulls the estimate toward the
global average. When $\text{support}\gg K$, the data dominate and the estimate
approaches the maximum-likelihood estimate. New patterns are therefore handled
with caution, while established patterns retain full sensitivity.

Intuitively, shrinkage asks how much the model should trust a pattern-specific
estimate instead of the broader historical baseline. An apparent probability of
1.0 based on 10 observations should not carry the same confidence as the same
probability based on 10{,}000 observations. This matters here because API
endpoints are created and changed frequently. Shrinkage prevents a small sample
from producing an extreme score, while allowing stable, well-observed patterns
to use their learned behavior at nearly full strength.

\subsection{Tiered Thresholds as Adaptive Significance Testing}
The four tiers correspond to reliability-dependent significance levels
$\alpha(r) \in \{0.01, 0.05, 0.10, 0.20\}$ for
$r \ge 0.75,\ [0.50,0.75),\ [0.25,0.50),\ <0.25$, respectively. Well-supported
patterns require stronger evidence, represented by lower $\alpha$, whereas
sparse patterns can be flagged with weaker evidence.

This interpretation helps explain why reliability affects both scoring and the
decision boundary. For a common endpoint, the model has enough history to define
normal behavior precisely, so a deviation must be statistically strong before it
is flagged. For a new or uncommon endpoint, the estimate is less precise and its
score has already been reduced by shrinkage. A lower threshold restores some
sensitivity so that a truly suspicious new pattern is not suppressed solely
because it has little history. The score reduction controls false positives,
while the tiered threshold preserves recall; neither mechanism provides the same
balance on its own.

\section{Experimental Results}

\subsection{Dataset}
The evaluation uses 10 days of general API request logs from a large cloud
environment, covering billions of HTTP requests and hundreds of gigabytes of
data per day.

\subsection{Detection Performance}
Table~\ref{tab:perf} summarizes the funnel. The statistical stage flags
$0.00003\%$ of traffic, while the full pipeline yields 2--5 high-confidence
threats.

\begin{table}[h]
\centering
\caption{Detection funnel.}
\label{tab:perf}
\begin{tabular}{ll}
\toprule
Metric & Value \\
\midrule
Total requests & billions \\
Statistical anomalies & 3{,}199 ($0.00003\%$) \\
After pattern filter & $\sim$1{,}500 \\
After deduplication & 5--15 \\
After LLM assessment & 2--5 \\
Reduction factor & $99.99997\%$ (to Stage 5) \\
\bottomrule
\end{tabular}
\end{table}

\subsection{Impact of Tiered Thresholds}
Table~\ref{tab:tiered} isolates the contribution of tiered thresholding on a
held-out set of 71 novel suspicious patterns. Tiering detects all 71 patterns,
with an absolute false-positive-rate increase of $0.006\%$.

\begin{table}[h]
\centering
\caption{Tiered vs.\ fixed thresholds.}
\label{tab:tiered}
\begin{tabular}{lll}
\toprule
Configuration & Novel patterns detected & False-positive rate \\
\midrule
Fixed threshold (baseline) & 0 / 71 ($0\%$) & $0.426\%$ \\
Tiered thresholds & 71 / 71 ($100\%$) & $0.432\%$ \\
\bottomrule
\end{tabular}
\end{table}

The fixed threshold misses these patterns because their low support reduces the
reliability-weighted score below a cutoff calibrated mainly by well-established
traffic. Tiering applies a lower decision boundary to those low-reliability
patterns, allowing their remaining behavioral and lexical evidence to trigger a
detection. Recall therefore rises from $0\%$ to $100\%$, while the false-positive
rate moves only from $0.426\%$ to $0.432\%$. This $0.006$ percentage-point cost
shows that the added sensitivity is concentrated in the sparse-pattern regime
rather than broadly relaxing the detector for all traffic.

\subsection{LLM-Assisted L1 SOC Triage}
The LLM stage automates the first level of SOC review after statistical filtering
and deduplication have reduced the candidate set to 5--15 anomalies. It does not
replace the statistical detector or rescore the full request stream. Instead, it
synthesizes the evidence already collected for each candidate and converts it
into a consistent, analyst-oriented assessment.

The batch prompt includes the raw URI and normalized pattern, request method,
response status, source and user-agent context, scanner indicators, statistical
and lexical scores, feature-level rarity evidence, and temporal information. The
LLM performs four L1 triage tasks: it assesses whether the request is plausibly
malicious, identifies a likely threat category, estimates operational severity,
and recommends the next investigation action. Its structured output contains a
malicious verdict, confidence, severity from 1 (highest) to 5 (lowest), threat
category, concise reasoning, and recommended action.

Severity reflects likely security impact and response urgency rather than rarity
alone. For example, a high-surprise 404 scan may be low severity because it was
blocked and resembles broad internet scanning, whereas a lower-surprise request
that reaches a sensitive management route may require immediate review. This
evidence synthesis is the main value of the automated L1 stage: it reduces
repetitive analyst work, applies a common triage rubric, and presents the SOC with
2--5 prioritized cases instead of a raw anomaly list. The original statistical
evidence and model reasoning remain attached to each result so that analysts can
validate the assessment rather than treating the LLM verdict as final authority.

\subsection{Manual Triage}
Of 18 anomalies manually reviewed, 15 were benign or expected activity (including
Outlook search queries and authorized internal monitoring) and 3 were real
threats (XSS attempts and admin-endpoint probing from external sources). Precision
was $16.7\%$ before the final filters and reached $100\%$ after multi-stage
filtering and LLM assessment.

\subsection{Operational Validation: Detection and Prioritization}
In deployment, detections are exported to a detection store and triaged by
LLM severity, where 1 is the most severe. Two findings from live traffic show how
the stages work together:
\begin{itemize}
  \item The statistical model flagged an F5 BIG-IP iControl REST
  remote-code-execution attempt (\texttt{/mgmt/tm/util/bash}) from behavior alone
  at a modest surprise score ($\approx 5$). The LLM layer then assigned Sev~2 and
  a malicious verdict, prioritizing for immediate paging a request surfaced by
  the statistical stage.
  \item A multi-day SSRF campaign targeting loopback and internal addresses
  (\texttt{/http:/localhost/}, \texttt{/https:/127.0.0.1/}) appeared as several
  low-volume, single-URI patterns, behavior consistent with targeted probing
  rather than mass scanning.
\end{itemize}
Opportunistic scanners produced generic patterns such as \texttt{/\{domain\}}
and \texttt{/\{token\}}, often with 404 responses. Some had high surprise scores,
but the LLM rated them as low severity (4--5). The two stages are complementary:
the statistical model provides the \emph{recall} needed to surface threats, while
the LLM layer provides the \emph{prioritization} needed for analyst review.

\section{Limitations and Future Work}
\textbf{Limitations.} The conditional-independence assumption does not always
hold; for example, user agent and source can be correlated, although careful
feature selection reduces this effect. New patterns use a default reliability of
$0.25$ until more data arrive, with daily updates reducing the cold-start period.
Attack patterns also change over time, so the model retrains on a rolling 7-day
window, and the base threshold requires periodic percentile recalibration.

\noindent\textbf{Future work.} Planned extensions include hierarchical Bayesian
models for feature correlations, online model updates, and active learning from
analyst feedback. Separate models may also improve results for HTTP, HTTPS, and
WebSocket traffic, while time-of-day and day-of-week features offer another area
for study.

\section{Conclusion}
We presented a framework for detecting anomalous API requests in general request
logs. It combines Factorized Naive Bayes over more than 60 features with
reliability weighting, tiered thresholds, and a six-stage pipeline that ends with
LLM severity assessment. On a held-out set, the system detected all 71 novel
suspicious patterns with a $0.006\%$ absolute increase in the false-positive
rate. In production, the pipeline reduces billions of daily requests to 2--5
threats for analyst review. Reliability weighting helps separate new legitimate
traffic from suspicious activity, while operational results show the value of
combining statistical recall with LLM-based prioritization.

\appendix
\section{Notation}
\begin{table}[h]
\centering
\begin{tabular}{ll}
\toprule
Symbol & Description \\
\midrule
$\mathbf{x}$ & feature vector (HTTP request) \\
$P(\mathbf{x})$ & joint probability of the feature vector \\
$S_{\text{raw}}$ & raw surprise score ($-\log P$) \\
$S_{\text{damped}}$ & damped surprise score \\
$S_{\text{final}}$ & reliability-weighted score \\
$r(\text{support})$ & reliability function \\
$K$ & reliability tuning parameter ($\approx 500$) \\
$\alpha$ & Laplace smoothing parameter ($1.0$) \\
$\gamma$ & damping exponent ($0.85$) \\
$\theta_{\text{base}}$ & base detection threshold \\
$\theta(r)$ & reliability-dependent threshold \\
$\beta$ & component-fallback penalty ($0.7$) \\
$m$ & number of missing probability components \\
\bottomrule
\end{tabular}
\end{table}

\section{Illustrative Configuration}
The values below are representative for reproducibility and do \emph{not} reflect
deployed operational settings.
\begin{verbatim}
ALPHA_SMOOTH                       = 1.0
MISSING_SUPPORT_RELIABILITY        = 0.25
K                                  = 500
SCORE_DAMPING_EXPONENT             = 0.85
COMPONENT_FALLBACK_PENALTY         = 0.70
TIERED_CUTOFF_HIGH_MIN_RELIABILITY = 0.75  ; FACTOR 1.00
TIERED_CUTOFF_MEDIUM_MIN_RELIABILITY = 0.50 ; FACTOR 0.70
TIERED_CUTOFF_LOW_MIN_RELIABILITY  = 0.25  ; FACTOR 0.40
TIERED_CUTOFF_VERY_LOW_FACTOR      = 0.20
THRESHOLD_PERCENTILE               = 0.999
ABS_MIN_SCORE                      = 1e-12
\end{verbatim}

\end{document}